\RequirePackage{fix-cm} 
\documentclass[preprint,11pt,numbers,sort&compress,nopreprintline]{elsarticle}
\usepackage[T1]{fontenc}
\usepackage{amsmath,amssymb,bm,graphicx,tabularx,geometry}
\IfFileExists{booktabs.sty}{\usepackage{booktabs}}{%
  \newcommand{\toprule}{\noalign{\hrule height .8pt\vskip 3pt}}
  \newcommand{\midrule}{\noalign{\vskip 3pt\hrule height .45pt\vskip 3pt}}
  \newcommand{\bottomrule}{\noalign{\vskip 3pt\hrule height .8pt}}}
\usepackage{tikz}
\usetikzlibrary{arrows.meta}
\usepackage{xcolor}
\usepackage{url}
\usepackage{hyperref}
\definecolor{ink}{HTML}{403436}
\definecolor{shred}{HTML}{A40006}
\definecolor{brick}{HTML}{D74034}
\definecolor{wine}{HTML}{7F0020}
\hypersetup{colorlinks=true,linkcolor=wine,citecolor=shred,urlcolor=shred,
  pdftitle={EDHamPy: a parallel computing package of exact diagonalization with applications to fractional topological order},
  pdfauthor={Xin Lu, Yifei Guan, Lichen Yu, Min Li, Yanran Shi, Jianpeng Liu}}
\journal{Computer Physics Communications}
\newcommand{\bk}{\mathbf{k}}
\newcommand{\bq}{\mathbf{q}}

\newcommand{\bQ}{\mathbf{Q}}
\newcommand{\bK}{\mathbf{K}}
\newcommand{\tmo}{tMoTe$_2$}
\renewcommand{\thefnote}{\ifcase\value{fnote}\or$\ast$\or$\dagger$\fi}

\begin{document}
\hypersetup{allcolors=shred}
\begin{frontmatter}
\title{EDHamPy: a parallel computing package of exact diagonalization\\ with applications to fractional topological order}

\author[sh]{Xin Lu\fnref{equal,correspondence}}
\author[sh]{Yifei Guan\fnref{equal}}
\author[sh]{Lichen Yu}
\author[sh]{Min Li}
\author[sh]{Yanran Shi}
\author[sh,lam]{Jianpeng Liu\fnref{correspondence}}
\address[sh]{School of Physical Science and Technology, ShanghaiTech Laboratory for Topological Physics, State Key Laboratory of Quantum Functional Materials, ShanghaiTech University, Shanghai 201210, China}
\address[lam]{Liaoning Academy of Materials, Shenyang 110167, China}
\fntext[equal]{Xin Lu and Yifei Guan contributed equally to this work.}
\fntext[correspondence]{Corresponding authors. \href{mailto:lvxin@shanghaitech.edu.cn}{lvxin@shanghaitech.edu.cn} (X.~Lu) and \href{mailto:liujp@shanghaitech.edu.cn}{liujp@shanghaitech.edu.cn} (J.~Liu).}

\begin{abstract}
Fractional Chern insulators exhibiting the fractional quantum anomalous Hall effect can emerge in a partially filled Chern band on a lattice even at zero magnetic field. We present \mbox{EDHamPy}, a parallel Python package for exact diagonalization on CPUs and GPUs. Starting from a continuum model, one can project the interaction onto a Chern band and calculate the low-energy spectrum on different momentum meshes. From the resulting many-body wavefunctions, \mbox{EDHamPy} calculates the static structure factor, orbital occupations and the particle or hole entanglement spectrum. One can also supply the matrix elements directly for multiband or multicomponent calculations. Most saliently, \mbox{EDHamPy} can perform large-scale calculations efficiently even on consumer hardware with limited memory, making exact diagonalization accessible to a wider community interested in fractional topological order.
\end{abstract}

\end{frontmatter}

\section*{Program summary}
\begingroup
\footnotesize
\setlength{\parindent}{0pt}
\setlength{\parskip}{3pt}
\textbf{Program title}\quad EDHamPy v1.0.0

\textbf{CPC Library link to program files}\quad To be assigned by the Technical Editor.

\textbf{Program website}\quad \url{https://edhampy.com}

\textbf{Licensing provisions}\quad GNU General Public License, version 3 (GPLv3).

\textbf{Programming language}\quad Python, with Numba and CUDA kernels.

\textbf{Nature of problem}\quad To distinguish a fractional Chern insulator from competing phases, we typically need to project the interaction onto a Chern band using the noninteracting Bloch wavefunctions, obtain the low-energy many-body manifold by exact diagonalization and analyze the resulting wavefunctions. Strong finite-size effects often require calculations on large systems, but at fixed filling the dimension of the Hilbert space grows exponentially with the number of orbitals. This calls for a memory-efficient package that combines these calculations and runs efficiently on widely available hardware.

\textbf{Solution method}\quad The graphical interface of EDHamPy, Model Forge, helps us project the interaction onto a selected band. EDHamPy uses generalized Lin tables and single-vector or block Lanczos iteration with full reorthogonalization. We can store the sparse Hamiltonian or generate its matrix elements as needed during the Lanczos iteration. Built-in routines analyze the low-energy states at fixed and varying boundary phases to identify fractional topological order.

\textbf{Additional comments and restrictions}\quad The CPU solver supports multiband and multicomponent models and MPI parallelization within a momentum sector. For single-band, single-component calculations, the GPU solver uses matrix-free thick-restart Lanczos on a single device. Each Fock bitstring represents up to 63 orbitals. For multicomponent models, the available diagnostics are orbital occupations and the particle entanglement spectrum.
\endgroup

\newpage
\section{Introduction}
\label{sec:introduction}

Fractional topological orders that support non-Abelian anyons offer a possible route to fault-tolerant topological quantum computation~\cite{wen-topological-order-1990,nayak-tqc-rmp08}. In a strong magnetic field, interacting electrons in a partially filled Landau level can exhibit the fractional quantum Hall effect~\cite{fqhe-tsui-prl82,FQH-laughlin-prl83}, a manifestation of the underlying fractional topological order. On a lattice, fractional Chern insulators (FCIs) exhibiting the fractional quantum anomalous Hall effect can emerge in a partially filled Chern band even at zero magnetic field~\cite{regnault-fci-prx11,sheng-fci-nc11,murdy-fci-prl11,tang-fci-prl11,sun-flatbands-prl11,qi-fqah-prl11}. Both systems can realize fractional topological orders~\cite{stormer-fqhe-rmp99,wen-fqh-review95,bernevig-frac-quant-2025,cao-fqahe-review-2026,li-fqah-moire-persp-2026}. FCIs have been observed in the Chern bands of moir\'e superlattices such as twisted bilayer MoTe$_2$ (\tmo)~\cite{fqah-optics-xu-nature23,fqah-mak-nature23,fqah-nature23,fqah-prx23,park-dissipationless-nphys26} and rhombohedral graphene aligned with hexagonal boron nitride~\cite{fqah-julong-nature24,fqah-julong-nature25,xie-hexalayer-nmat25,butler-third-arxiv26}. A half-filled moir\'e band may host a non-Abelian Moore--Read state~\cite{moore-read-1991,liu-nonabelian-fci-prl25}. In \tmo{} at a twist angle of $1.89^\circ$, numerical calculations suggest such a state at half filling of the second moir\'e valence band~\cite{zhangyang_multiple_chern_band_tmote2_prl25}. Near $3.6^\circ$, a composite Fermi liquid has been proposed at half filling of the topmost valence band~\cite{ashvin-cfl-prl23}. Unlike a Landau level, a Chern band generally has a finite bandwidth and nonuniform Berry curvature and quantum metric~\cite{sondhi-fci-prb12,bergholtz-fci-review-2013,roy-geometry-prb14,jackson2015}. Its Chern number can exceed unity~\cite{liu-higherchern-prl12,li-highchern-nature26}. In an ideal flat band with $C>1$, the single-particle states can be described in terms of $C$ flavors related by lattice translations~\cite{dong-higher-chern-prr23,wang-ideal-bands-prr23}. Even in the flat-band limit, particle--hole symmetry can be absent~\cite{lauchli-fci-prl-2013,abouelkomsan2023,perea2025}. Moir\'e superlattices can be assembled from a wide variety of materials~\cite{andrei-moire-nrm21}. The choice of materials, number of layers and stacking order can change the Chern number~\cite{lu2026review}. Even for the same materials, we can tune the dispersion and quantum geometry by varying the twist angle, strain or displacement field~\cite{bi-strain-prb19,andrei-macdonald-nmat20,wang-fci-mote2-prl24}. In magic-angle twisted bilayer graphene (TBG)~\cite{bistritzer-macdonald-pnas11,cao-insulator-nature18,cao-superconductivity-nature18}, for example, the stability of an FCI depends on both the bandwidth and the quantum geometry~\cite{Daniel-Ashvin-fci-tbg-arxiv21}. Patterned superlattices can also host Chern bands and may offer similar control through their geometry, period and gate voltages~\cite{ghorashi-superlattice-prl23,shi-kagome-prl25,guan-patterned-arxiv26}. With so many possibilities, theoretical calculations are needed to understand how fractional topological states arise and what stabilizes them. This understanding can guide the choice of materials and experimental conditions for realizing a given fractional state.

Exact diagonalization (ED) gives the low-energy spectrum and wavefunctions in each momentum sector without assuming a particular form of the many-body state~\cite{lin1993,fehskhe-book}. To determine whether the gap above the FCI ground-state manifold remains finite in the thermodynamic limit, we need to study successively larger samples at fixed filling. The dimension of the Hilbert space, however, grows exponentially with the number of orbitals, that is the key challenge of ED techniques. For example, at one-third filling of a single spin- and valley-polarized band, the average dimension per momentum sector grows from about one million to nearly eight billion as the number of orbitals increases from 30 to 45. Even at fixed particle number and filling, the low-energy spectrum can depend on the aspect ratio of the torus~\cite{peterson-torus-prb08}. For a fixed number of orbitals, tilted periodic boundary conditions allow us to vary the shape of the momentum mesh~\cite{lauchli-fci-prl-2013,repellin-z2fci-prb-2014}. Its shape determines whether it contains the ordering wave vector of a competing charge density wave~\cite{wilhelm-fcicdwTBG-prb-2021,lu2026review}. When the interaction energy approaches the band separation, interband mixing may require a multiband calculation~\cite{yu-R5GED-prb-2025,li-multibandED-prb-2025,lu2026review}. A fractional topological insulator formed in two time-reversed Chern bands requires a multicomponent calculation~\cite{goerbig-fqsh-epjb12,sondhi-fci-prb12,repellin-z2fci-prb-2014,kwan-fti-commphys26}. In TBG, multicomponent ED has been used to study spin and valley polarization~\cite{regnault-tbg-ed,macdonald-tbg-ed-prl21}.

DiagHam~\cite{diagham}, developed by Nicolas Regnault and his collaborators, has long been used to study fractional quantum Hall states and FCIs. Regnault and Bernevig used it in their pioneering study of the FCI at $1/3$ filling on a checkerboard lattice~\cite{regnault-fci-prx11}. DiagHam provides parallel C++ programs for a wide variety of lattice models and tools for characterizing the low-energy states~\cite{diagham}. MOSAIC~\cite{mosaic,zhang-mosaic-arxiv26} also provides a single-band, single-component FCI ED solver for CPUs and GPUs. Nevertheless, for continuum models, changing the momentum mesh requires consistent changes in the momentum labels for both projection and diagonalization. It is thus useful to have a single memory-efficient, high-performance package in which we can start from a continuum model, calculate the many-body ground states and analyze their properties.

In this work, we present EDHamPy, a parallel Python package for ED on CPUs and GPUs. In its graphical interface, Model Forge, we can specify a continuum Hamiltonian, inspect the dispersion and select a band and a momentum mesh. Model Forge then calculates the Bloch wavefunctions and projects the interaction onto this band. We can reuse the input at different fillings or repeat the projection on another mesh without relabeling orbitals by hand. One can also supply the interaction matrix elements and single-particle energies directly for multiband or multicomponent calculations. For selected low-energy states, EDHamPy calculates the static structure factor~\cite{wilhelm-fcicdwTBG-prb-2021}, orbital occupations and particle or hole entanglement spectrum~\cite{sterdyniak2011,sterdyniak-pes-prb12,regnault-fci-prx11,perea2025}. By varying the boundary phases, we can follow the spectral flow under flux insertion~\cite{oshikawa2000,liu2021tdbg} and calculate the many-body Chern number of the entire manifold~\cite{niu1985,hatsugai2004,fukui2005}. Most saliently, EDHamPy can perform large-scale calculations efficiently even with limited memory. For example, consider 24 electrons in a flat band of chiral TBG on a $6\times6$ mesh. At zero momentum, the nonzero off-diagonal matrix elements alone would occupy $278$~GiB in double precision, whereas a single vector occupies $0.52$~GiB. In matrix-free mode, we evaluate these matrix elements on-the-fly and obtain the four lowest energies in each of the 36 sectors within two hours on a single NVIDIA GeForce RTX~4090D with 24~GB of memory.

The paper is organized as follows. Sections~\ref{sec:methods} and~\ref{sec:usage} describe the numerical methods and the use of EDHamPy, respectively. In Sec.~\ref{sec:examples} we present applications and benchmarks for Landau levels and chiral TBG. We discuss future extensions in Sec.~\ref{sec:discussion}.

\section{Theoretical framework and numerical methods}
\label{sec:methods}

\begin{figure}[!t]
\centering
\includegraphics[width=.85\linewidth]{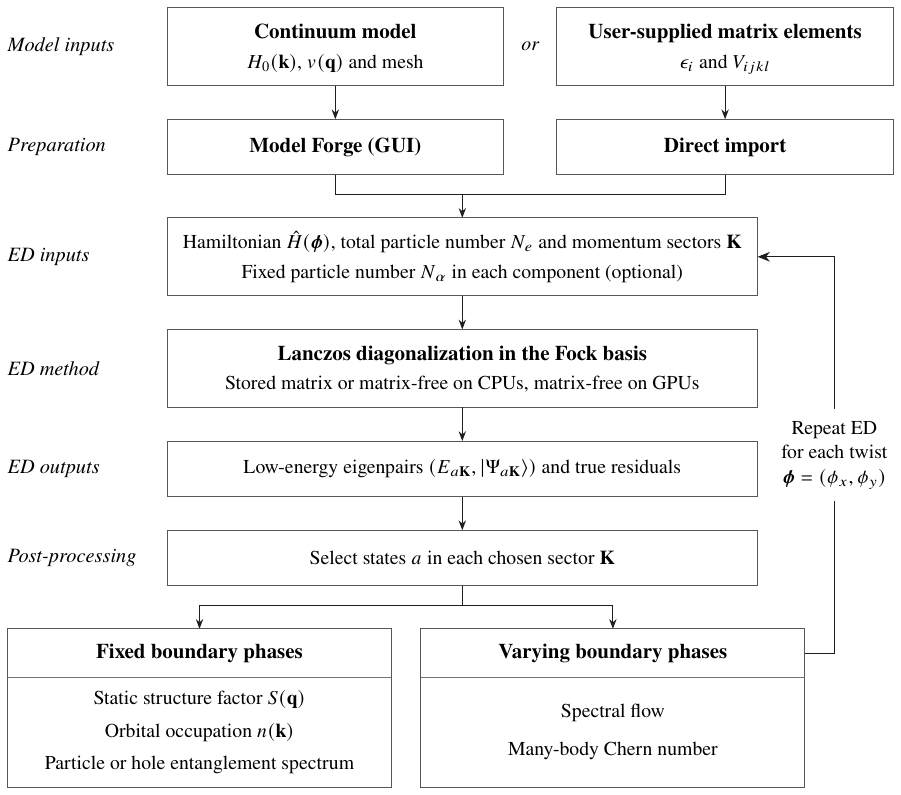}
\caption{EDHamPy workflow. The loop indicates that we repeat the projection and diagonalization for each boundary twist. The GPU solver uses single-vector thick-restart Lanczos. For multicomponent models, the available diagnostics are orbital occupations and the particle entanglement spectrum.}
\label{fig:workflow}
\end{figure}

\subsection{Computational workflow}
\label{sec:workflow}

Given a continuum Hamiltonian $H_0(\bk)$, we first need to choose a supercell. This choice fixes the momenta mesh at which we calculate the Bloch wavefunctions. In Model Forge, the graphical user interface of EDHamPy, we use these wavefunctions to project the interaction onto the band of interest. The resulting matrix elements $V_{ijkl}$ and single-particle energies $\epsilon_i$ specify the many-body Hamiltonian. One can also supply $V_{ijkl}$ and $\epsilon_i$ directly. Both procedures give the same type of input file for the ED solver (Fig.~\ref{fig:workflow}).

For a fixed set of orbitals we can use the same input file at different fillings and in different total momentum sectors. In each sector we can either store the sparse Hamiltonian or evaluate its action on a vector directly from the fermion operators. We then select the low-energy states to be analyzed. To follow these states as we vary the boundary phases, we repeat both the projection and the diagonalization. Below we describe the projection for a single moir\'e band. For the Landau-level examples in Sec.~\ref{sec:examples}, we supply the interaction matrix elements in a basis of guiding-center orbitals.

\subsection{Finite momentum meshes and interaction projection}
\label{sec:projection}

\paragraph{Choice of supercell}
Let $\mathbf R_1$ and $\mathbf R_2$ be the primitive vectors of the moir\'e superlattice. We construct a supercell by imposing periodic boundary conditions along
\begin{equation}
  \mathbf L_i=\sum_{j=1}^2 S_{ij}\mathbf R_j,\qquad
  S_{ij}\in\mathbb Z,\qquad N_s=|\det S|.
  \label{eq:supercell}
\end{equation}
The sample contains $N_s$ moir\'e unit cells. There are thus $N_s$ inequivalent momenta satisfying $\exp(i\bk\cdot\mathbf L_i)=1$ for $i=1,2$. Let $\mathbf b_i\cdot\mathbf R_j=2\pi\delta_{ij}$. Writing $\bk=x_1\mathbf b_1+x_2\mathbf b_2$, we obtain $S\mathbf x\in\mathbb Z^2$, with $\mathbf x$ defined modulo an integer vector.

A common shift $\boldsymbol{\kappa}$ of the mesh gives boundary phases $\exp(i\boldsymbol{\kappa}\cdot\mathbf L_i)$. At fixed $N_e$ the total momentum shifts by $N_e\boldsymbol{\kappa}$. One can therefore keep the same integer addition tables and evaluate the Bloch states at the shifted momenta, as required for flux insertion in Sec.~\ref{sec:postprocessing}.

For a diagonal $S$, $|S_{11}|$ and $|S_{22}|$ must be integer factors of $N_s$. If $|\mathbf R_1|=|\mathbf R_2|$ and $N_s=27$, the closest one can come to equal side lengths is then a $9\times3$ supercell. On a triangular lattice with $\mathbf R_1$ and $\mathbf R_2$ at $60^\circ$, we can instead choose the tilted supercell
\begin{equation}
  S_{27}=\begin{pmatrix}3&3\\-3&6\end{pmatrix},
  \label{eq:s27}
\end{equation}
which has the same area and two sides of length $\sqrt{27}\,|\mathbf R_1|$. Tilted supercells thus allow us to vary the number of particles at fixed filling while keeping the two side lengths comparable~\cite{lauchli-fci-prl-2013,repellin-z2fci-prb-2014,lu2026review}. To see why the aspect ratio matters, consider 16 electrons in the half-filled second Landau level on a rectangular torus. In the zero-thickness limit, Peterson \emph{et al.}~\cite{peterson-torus-prb08} found that the three lowest states were less clearly separated from the rest of the spectrum at an aspect ratio of $0.75$ than at $0.99$. To study the competition between different phases such as FCI and density wave states, one also needs to check whether the mesh contains the ordering wave vectors of the considered phases.

\begin{figure}[htbp]
\centering
\begin{tikzpicture}[x=3.75cm,y=3.75cm,font=\small]

\begin{scope}[shift={(0.000,0)}]
\draw[draw=black!54,fill=black!3,thick] (0,.57735)--(.5,.288675)--(.5,-.288675)--(0,-.57735)--(-.5,-.288675)--(-.5,.288675)--cycle;
\node[text=black] at (0,.725) {(a)\enspace $N_s=27$};
\fill[black] (0.0000000,0.0000000) circle[radius=2.50pt];
\draw[black!75,line width=.65pt] (0,0) circle[radius=3.65pt];
\fill[black!87] (0.3333333,0.0000000) circle[radius=1.75pt];
\fill[black!87] (-0.3333333,0.0000000) circle[radius=1.75pt];
\fill[black!87] (0.1666667,0.0962250) circle[radius=1.75pt];
\fill[black!87] (-0.5000000,0.0962250) circle[radius=1.75pt];
\fill[black!87] (-0.1666667,0.0962250) circle[radius=1.75pt];
\fill[black!87] (0.3333333,0.1924501) circle[radius=1.75pt];
\fill[black!87] (-0.3333333,0.1924501) circle[radius=1.75pt];
\fill[black!87] (0.0000000,0.1924501) circle[radius=1.75pt];
\fill[black!87] (0.0000000,-0.5773503) circle[radius=1.75pt];
\fill[black!87] (-0.1666667,0.2886751) circle[radius=1.75pt];
\fill[black!87] (0.1666667,0.2886751) circle[radius=1.75pt];
\fill[black!87] (0.1666667,-0.4811252) circle[radius=1.75pt];
\fill[black!87] (0.0000000,0.3849002) circle[radius=1.75pt];
\fill[black!87] (-0.1666667,-0.4811252) circle[radius=1.75pt];
\fill[black!87] (-0.1666667,0.4811252) circle[radius=1.75pt];
\fill[black!87] (0.1666667,0.4811252) circle[radius=1.75pt];
\fill[black!87] (0.0000000,-0.3849002) circle[radius=1.75pt];
\fill[black!87] (0.0000000,0.5773503) circle[radius=1.75pt];
\fill[black!87] (-0.1666667,-0.2886751) circle[radius=1.75pt];
\fill[black!87] (0.1666667,-0.2886751) circle[radius=1.75pt];
\fill[black!87] (-0.3333333,-0.1924501) circle[radius=1.75pt];
\fill[black!87] (0.0000000,-0.1924501) circle[radius=1.75pt];
\fill[black!87] (0.3333333,-0.1924501) circle[radius=1.75pt];
\fill[black!87] (-0.1666667,-0.0962250) circle[radius=1.75pt];
\fill[black!87] (0.1666667,-0.0962250) circle[radius=1.75pt];
\fill[black!87] (0.5000000,-0.0962250) circle[radius=1.75pt];
\end{scope}
\begin{scope}[shift={(1.280,0)}]
\draw[draw=black!54,fill=black!3,thick] (0,.57735)--(.5,.288675)--(.5,-.288675)--(0,-.57735)--(-.5,-.288675)--(-.5,.288675)--cycle;
\node[text=black] at (0,.725) {(b)\enspace $N_s=27$};
\fill[black] (0.0000000,0.0000000) circle[radius=2.50pt];
\draw[black!75,line width=.65pt] (0,0) circle[radius=3.65pt];
\fill[black!87] (0.1666667,-0.0320750) circle[radius=1.75pt];
\fill[black!87] (0.3333333,-0.0641500) circle[radius=1.75pt];
\fill[black!87] (-0.5000000,-0.0962250) circle[radius=1.75pt];
\fill[black!87] (-0.3333333,-0.1283001) circle[radius=1.75pt];
\fill[black!87] (-0.1666667,-0.1603751) circle[radius=1.75pt];
\fill[black!87] (0.0000000,-0.1924501) circle[radius=1.75pt];
\fill[black!87] (0.1666667,-0.2245251) circle[radius=1.75pt];
\fill[black!87] (0.3333333,-0.2566001) circle[radius=1.75pt];
\fill[black!87] (-0.5000000,-0.2886751) circle[radius=1.75pt];
\fill[black!87] (-0.3333333,-0.3207501) circle[radius=1.75pt];
\fill[black!87] (-0.1666667,-0.3528252) circle[radius=1.75pt];
\fill[black!87] (0.0000000,-0.3849002) circle[radius=1.75pt];
\fill[black!87] (0.1666667,-0.4169752) circle[radius=1.75pt];
\fill[black!87] (-0.1666667,0.4169752) circle[radius=1.75pt];
\fill[black!87] (0.0000000,0.3849002) circle[radius=1.75pt];
\fill[black!87] (0.1666667,0.3528252) circle[radius=1.75pt];
\fill[black!87] (0.3333333,0.3207501) circle[radius=1.75pt];
\fill[black!87] (0.0000000,-0.5773503) circle[radius=1.75pt];
\fill[black!87] (-0.3333333,0.2566001) circle[radius=1.75pt];
\fill[black!87] (-0.1666667,0.2245251) circle[radius=1.75pt];
\fill[black!87] (0.0000000,0.1924501) circle[radius=1.75pt];
\fill[black!87] (0.1666667,0.1603751) circle[radius=1.75pt];
\fill[black!87] (0.3333333,0.1283001) circle[radius=1.75pt];
\fill[black!87] (0.5000000,0.0962250) circle[radius=1.75pt];
\fill[black!87] (-0.3333333,0.0641500) circle[radius=1.75pt];
\fill[black!87] (-0.1666667,0.0320750) circle[radius=1.75pt];
\end{scope}
\begin{scope}[shift={(2.560,0)}]
\draw[draw=black!54,fill=black!3,thick] (0,.57735)--(.5,.288675)--(.5,-.288675)--(0,-.57735)--(-.5,-.288675)--(-.5,.288675)--cycle;
\node[text=black] at (0,.725) {(c)\enspace $N_s=36$};
\fill[black] (0.0000000,0.0000000) circle[radius=2.50pt];
\draw[black!75,line width=.65pt] (0,0) circle[radius=3.65pt];
\fill[black!87] (-0.0833333,0.1443376) circle[radius=1.75pt];
\fill[black!87] (-0.1666667,0.2886751) circle[radius=1.75pt];
\fill[black!87] (-0.2500000,0.4330127) circle[radius=1.75pt];
\fill[black!87] (0.1666667,-0.2886751) circle[radius=1.75pt];
\fill[black!87] (0.0833333,-0.1443376) circle[radius=1.75pt];
\fill[black!87] (0.1666667,0.0000000) circle[radius=1.75pt];
\fill[black!87] (0.0833333,0.1443376) circle[radius=1.75pt];
\fill[black!87] (0.0000000,0.2886751) circle[radius=1.75pt];
\fill[black!87] (-0.0833333,0.4330127) circle[radius=1.75pt];
\fill[black!87] (0.3333333,-0.2886751) circle[radius=1.75pt];
\fill[black!87] (0.2500000,-0.1443376) circle[radius=1.75pt];
\fill[black!87] (0.3333333,0.0000000) circle[radius=1.75pt];
\fill[black!87] (0.2500000,0.1443376) circle[radius=1.75pt];
\fill[black!87] (0.1666667,0.2886751) circle[radius=1.75pt];
\fill[black!87] (0.0833333,0.4330127) circle[radius=1.75pt];
\fill[black!87] (0.0000000,0.5773503) circle[radius=1.75pt];
\fill[black!87] (0.4166667,-0.1443376) circle[radius=1.75pt];
\fill[black!87] (0.5000000,0.0000000) circle[radius=1.75pt];
\fill[black!87] (0.4166667,0.1443376) circle[radius=1.75pt];
\fill[black!87] (0.3333333,0.2886751) circle[radius=1.75pt];
\fill[black!87] (0.2500000,0.4330127) circle[radius=1.75pt];
\fill[black!87] (-0.3333333,-0.2886751) circle[radius=1.75pt];
\fill[black!87] (-0.4166667,-0.1443376) circle[radius=1.75pt];
\fill[black!87] (-0.3333333,0.0000000) circle[radius=1.75pt];
\fill[black!87] (-0.4166667,0.1443376) circle[radius=1.75pt];
\fill[black!87] (0.0000000,-0.5773503) circle[radius=1.75pt];
\fill[black!87] (-0.0833333,-0.4330127) circle[radius=1.75pt];
\fill[black!87] (-0.1666667,-0.2886751) circle[radius=1.75pt];
\fill[black!87] (-0.2500000,-0.1443376) circle[radius=1.75pt];
\fill[black!87] (-0.1666667,0.0000000) circle[radius=1.75pt];
\fill[black!87] (-0.2500000,0.1443376) circle[radius=1.75pt];
\fill[black!87] (-0.3333333,0.2886751) circle[radius=1.75pt];
\fill[black!87] (0.0833333,-0.4330127) circle[radius=1.75pt];
\fill[black!87] (0.0000000,-0.2886751) circle[radius=1.75pt];
\fill[black!87] (-0.0833333,-0.1443376) circle[radius=1.75pt];
\end{scope}
\end{tikzpicture}
\caption{Allowed momenta in the first moir\'e Brillouin zone for (a) the tilted supercell of Eq.~\eqref{eq:s27}, (b) the 27-cell sample of Sec.~\ref{sec:tbg}, and (c) a $6\times6$ supercell. The circled dot marks $\Gamma$. Only one representative of each set of equivalent boundary points is shown. The corresponding EDHamPy meshes are \texttt{tilted27A}, \texttt{tilted27B}, and \texttt{non\_tilted(6,6)}.}
\label{fig:meshes}
\end{figure}
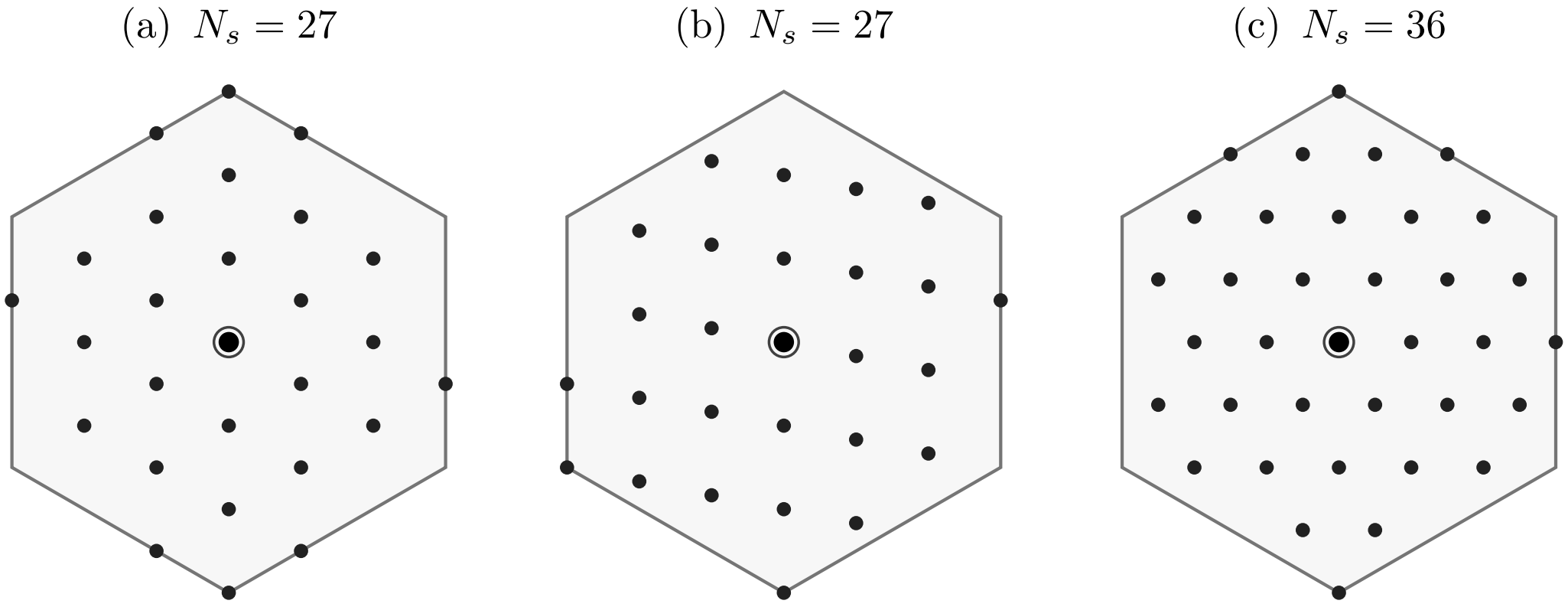

For a $6\times6$ supercell, one can label the momenta by the numbers of steps along $\mathbf b_1/6$ and $\mathbf b_2/6$. For a tilted supercell, even a single step may involve both reciprocal vectors. For example, the two rows of $S_{27}$ impose the conditions $3(x_1+x_2)\in\mathbb Z$ and $3(-x_1+2x_2)\in\mathbb Z$. Adding them gives $9x_2\in\mathbb Z$. We can thus write $x_2=m/9$ and, from the second condition, $x_1=2m/9+n/3$. The momenta in Fig.~\ref{fig:meshes}(a) are therefore given, modulo a moir\'e reciprocal lattice vector, by
\begin{equation}
  \bk_{mn}\equiv m\,\frac{2\mathbf b_1+\mathbf b_2}{9}
                +n\,\frac{\mathbf b_1}{3},\qquad
  m=0,\ldots,8,\quad n=0,1,2.
  \label{eq:k27}
\end{equation}
There are nine distinct values of $x_2$ and, for each $x_2$, three distinct values of $x_1$ modulo one. Thus 9 and 3 specify the periods of the two momentum labels even though the supercell has equal side lengths.

EDHamPy assigns the index $3m+n$ to $\bk_{mn}$ on this mesh. In the momentum addition table, the first and second labels are added modulo 9 and 3, respectively. This determines the final orbital within a given band, but the interaction also depends on the momentum transferred to the electron. For example, adding $\mathbf b_1/3$ to $\bk_{0,1}=\mathbf b_1/3$ gives $2\mathbf b_1/3$. Its representative in the first Brillouin zone is $\bk_{0,2}=-\mathbf b_1/3$. The difference between the final and initial momenta in this zone is $-2\mathbf b_1/3$. We must add back $\mathbf b_1$ to recover the actual momentum transfer.

\paragraph{Projected interaction}
In the continuum model we expand the Bloch wavefunction of energy $\epsilon_i$ and momentum $\bk_i$ in plane waves,
\begin{equation}
  \psi_{i\alpha}(\mathbf r)=\frac{1}{\sqrt A}
     \sum_{\mathbf G}u_{i\alpha}(\mathbf G)
     e^{i(\bk_i+\mathbf G)\cdot\mathbf r},\qquad
  \sum_{\alpha,\mathbf G}|u_{i\alpha}(\mathbf G)|^2=1.
  \label{eq:plane_waves}
\end{equation}
Here $A=N_s|\mathbf R_1\times\mathbf R_2|$ is the area of the sample, $\alpha$ labels the internal degrees of freedom such as the layer, and $\mathbf G$ runs over the moir\'e reciprocal lattice vectors retained in the plane-wave expansion. A momentum transfer $\bq$ connects a plane wave $\bk_l+\mathbf G$ to $\bk_i+\mathbf G'$ if $\bq=\bk_i-\bk_l+\bQ$, where $\bQ=\mathbf G'-\mathbf G$. The corresponding density form factor is
\begin{equation}
  F_{il}(\bq)=\langle\psi_i|e^{i\bq\cdot\mathbf r}|\psi_l\rangle
    =\sum_{\alpha,\mathbf G}
       u_{i\alpha}^*(\mathbf G+\bQ)u_{l\alpha}(\mathbf G).
  \label{eq:ff}
\end{equation}
Only pairs of plane waves present in the expansion contribute to this sum. In particular, different values of $\bQ$ can connect the same two orbitals with different amplitudes. For a density--density interaction such as the Coulomb interaction, the second electron receives momentum $-\bq$. The projected matrix element is then
\begin{equation}
 V_{ijkl}=\frac{1}{A}\sum_{\bq\ne0}v(\bq)\,
               F_{il}(\bq)F_{jk}(-\bq),
 \label{eq:V}
\end{equation}
where $\bq$ runs over the reciprocal lattice of the supercell. Both form factors can be nonzero only if $\bk_i+\bk_j\equiv\bk_k+\bk_l$ modulo a moir\'e reciprocal lattice vector. Model Forge retains all transfers allowed by the plane-wave expansions, including the reciprocal lattice shifts introduced upon folding the momenta into the first Brillouin zone.

Neglecting the layer separation, we use the Thomas-Fermi screened Coulomb interaction. Its two-dimensional Fourier transform in SI units is
\begin{equation}
 v(\bq)=\frac{e^2}{2\epsilon_0\epsilon_r\sqrt{|\bq|^2+\kappa^2}},
 \label{eq:screen}
\end{equation}
where $e$ is the elementary charge, $\epsilon_0$ is the vacuum permittivity, $\epsilon_r$ is the relative permittivity, and $\kappa$ is the screening wave number. A uniform neutralizing background cancels the $\bq=0$ contribution in Eq.~\eqref{eq:V}. The projected Hamiltonian takes the form
\begin{equation}
 \hat H=\frac{1}{2}\sum_{ijkl}V_{ijkl}c_i^\dagger c_j^\dagger c_k c_l
 +\sum_{i=0}^{M-1}\epsilon_i c_i^\dagger c_i+\mathrm{cst},
 \label{eq:ham}
\end{equation}
where $M$ is the number of orbitals and $\mathrm{cst}$ is an energy offset. The factor $1/2$ accounts for the two orderings of a particle pair. Thus the four-index tensor in Eq.~\eqref{eq:V} already includes the inverse area, whereas the factor $1/2$ is applied when constructing the operator in Eq.~\eqref{eq:ham}.

\paragraph{Particle--hole transformation}
Consider a single-component band with one orbital at each momentum. We define $h_i^\dagger=c_i$, taking the filled band as the hole vacuum. Normal ordering the interaction in Eq.~\eqref{eq:ham} with respect to this vacuum gives a two-body interaction between holes, a one-body term, and a constant. For the pair-symmetric interaction of Eq.~\eqref{eq:V}, the energy of a hole in orbital $i$, measured from the filled band, is~\cite{perea2025,abouelkomsan2023}
\begin{equation}
  \epsilon_i^{h}=-\epsilon_i-\sum_j\big(V_{ijji}-V_{ijij}\big).
  \label{eq:hole}
\end{equation}
The first term accounts for the single-particle energy of the missing electron. The second accounts for its direct and exchange interactions with the remaining electrons. The sum in Eq.~\eqref{eq:hole} is independent of $i$ in a homogeneous Landau level. In a Chern band it can vary with $i$ even when all the $\epsilon_i$ are equal~\cite{lauchli-fci-prl-2013,abouelkomsan2023}. Consequently, switching off the bare dispersion in Model Forge leaves the interaction-induced dispersion intact. The program keeps the constant term as well, so that the absolute energies can be compared in the two representations.

\subsection{Fock basis and generalized Lin tables}
\label{sec:lin}

For $N_e$ electrons distributed among $M$ orbitals, the $\binom{M}{N_e}$ Slater determinants form a complete orthonormal basis for the Hilbert space of the finite system. We label each of them by a \emph{Fock bitstring} $n_{M-1}\cdots n_1 n_0$, where $n_i=1$ if orbital $i$ is occupied and $n_i=0$ otherwise. Orbital 0 corresponds to the rightmost bit. We store the bitstring as the integer $n=\sum_{i=0}^{M-1}2^i n_i$ and order the creation operators from left to right by increasing orbital index. For example, with $M=6$,
\[
  |100101\rangle=c_0^\dagger c_2^\dagger c_5^\dagger
  |\mathrm{vac}\rangle,\qquad n=2^0+2^2+2^5=37.
\]

In a single band with one component, $M=N_s$. If each component $\alpha$ has $M_\alpha$ orbitals and a separately conserved particle number $N_\alpha$, there are $\prod_\alpha\binom{M_\alpha}{N_\alpha}$ allowed Fock bitstrings. Translational invariance further restricts the basis at a given total momentum $\mathbf K$ to $D_{\mathbf K}$ bitstrings. Consider the list of these bitstrings in order of increasing $n$. A two-body scattering process changes at most four bits of $n$, but the resulting integer does not directly give the position of the new bitstring in this list. A binary search takes $O(\log D_{\mathbf K})$ comparisons. Repeating this search for every allowed scattering process at each Lanczos step can be costly.

With Lin tables~\cite{lin1990,danceq}, the number of lookups depends only on the number of parts into which we divide the Fock bitstring. For a fixed partition it is thus $O(1)$ in $D_{\mathbf K}$. To see how this works, let us first fix only $N_e$ and write $n=2^w h+\ell$, where $\ell$ contains the $w$ lowest bits. All bitstrings with the same high part $h$ are consecutive. In the example above, taking $w=3$ gives $h=(100)_2$ and $\ell=(101)_2$. Since $h$ contains one electron, the possible low parts are \texttt{011}, \texttt{101}, and \texttt{110}. The smaller high parts \texttt{000}, \texttt{001}, \texttt{010}, and \texttt{011} admit $1$, $3$, $3$, and $3$ low parts, respectively. The zero-based index of \texttt{100101} is thus $10+1=11$.

For fixed $N_e$ alone, the number of allowed low parts follows from a binomial coefficient. Once we also fix the total momentum and the particle number of each component, two high parts with the same number of electrons can admit different sets of low parts. We therefore tabulate the offsets and the ranks within each set. Denoting the conserved quantum numbers collectively by $Q$, we obtain~\cite{danceq}
\begin{equation}
  r_Q(n)=d_Q(h)+r^{\mathrm{low}}_{Q-Q(h)}(\ell).
  \label{eq:lin}
\end{equation}
Here $d_Q(h)$ counts the Fock bitstrings in the sector with a high part smaller than $h$, and the second term gives the position of $\ell$ among the low parts with quantum numbers $Q-Q(h)$. Momentum subtraction is understood modulo a reciprocal lattice vector. All high parts with the same $Q(h)$ thus share a single table of low-part ranks. We can repeat this construction for any number of parts. Each intermediate part contributes an offset determined by its bits and the quantum numbers accumulated in the higher parts.

In a matrix-free calculation, we repeatedly look up the offset and the rank in Eq.~\eqref{eq:lin}. Splitting a 36-bit string into two equal parts gives $2^{18}$ entries in each array. The 64-bit offsets and 32-bit ranks together occupy $3$~MiB. If both arrays fit in the L3 or even the L2 cache, most lookups can be made without accessing main memory. The effect of cache size on lookup time was studied in detail in DanceQ~\cite{danceq}.

Dividing the bitstring into more parts can reduce the table sizes, but each additional part requires another lookup and an offset calculation. The fastest partition therefore depends on both the system and the hardware. On CPUs, we can divide the bitstring into two, three or four parts. For a given number of parts, EDHamPy chooses their widths to keep the Lin tables small. In practice, two parts generally suffice for a single-component band with $N_s\leq 36$.

\subsection{Lanczos iteration with full reorthogonalization and thick restart}
\label{sec:lanczos}

In a given momentum sector we usually need only a few of the lowest eigenvalues of the Hamiltonian $H$ and the corresponding eigenvectors. Starting from a normalized vector $v_1$, the Lanczos method~\cite{lanczos1950,parlett1998} builds an orthonormal basis $U_j=(v_1,\ldots,v_j)$ of the Krylov subspace spanned by $v_1,Hv_1,\ldots,H^{j-1}v_1$. Diagonalizing the much smaller matrix $T_j=U_j^\dagger H U_j$ gives
\[
 T_j y_a=E_a y_a,\qquad u_a=U_j y_a .
\]
The Ritz values $E_a$ and Ritz vectors $u_a$ approximate the eigenvalues and eigenvectors of $H$.

Since $H$ is Hermitian, in exact arithmetic we need only subtract the components of $Hv_j$ along $v_j$ and, for $j>1$, $v_{j-1}$. If the remainder is nonzero, normalizing it gives $v_{j+1}$. Indeed, for $i<j-1$, $Hv_i$ lies in the span of the first $j-1$ vectors, so that $\langle v_i|H|v_j\rangle=\langle Hv_i|v_j\rangle=0$. This three-term recurrence makes $T_j$ tridiagonal.

In finite precision, however, the vectors can lose orthogonality as a Ritz value converges~\cite{paige1976}. The iteration can then reproduce an already converged state, giving a spurious degeneracy. We therefore use full reorthogonalization (FRO), in which each new vector is orthogonalized against the entire current basis by two passes of classical Gram--Schmidt~\cite{parlett1998}.

FRO requires storing the basis, which alone takes $jD_{\mathbf K}$ complex numbers. To limit this storage, we can restart the iteration when the basis reaches a prescribed size $m$. In the thick-restart Lanczos method~\cite{wu2000}, we keep the Ritz vectors corresponding to the $p$ lowest Ritz values. Their residuals $Hu_a-E_a u_a$ are all proportional to $v_{m+1}$ in exact arithmetic, so that we can resume the expansion from this one direction. For $k$ requested states we choose $k\leq p<m$. Increasing $p$ preserves more of the low-energy subspace but leaves room for only $m-p$ new vectors before the next restart.

\subsection{Action of the many-body Hamiltonian}
\label{sec:hx}

Each Lanczos step requires the action of $H$ on a vector $x$. In the Fock basis we evaluate
\begin{equation}
   (Hx)_t=\sum_s \langle t|\hat H|s\rangle x_s.
   \label{eq:hx}
\end{equation}
If different threads start from different source states $|s\rangle$, they may simultaneously add contributions to the same entry of $Hx$. We instead assign each thread a set of target states $|t\rangle$. Threads can then read the same $x_s$ while writing to distinct output entries.

Consider a term $c_i^\dagger c_j^\dagger c_k c_l$ with four distinct orbital indices. For this term to contribute to $(Hx)_t$, orbitals $i,j$ must be occupied and $k,l$ must be empty in the target bitstring. Moving the two electrons from $i,j$ back to $k,l$ gives the source bitstring, whose index $s$ is given by Eq.~\eqref{eq:lin}. Although we trace the scattering process backwards, the coefficient in Eq.~\eqref{eq:hx} is that of the forward process from $s$ to $t$. This distinction matters for the complex $V_{ijkl}$ of a Chern band.

On CPUs we can evaluate Eq.~\eqref{eq:hx} in two ways. In the matrix-element (ME) mode we calculate the nonzero many-body matrix elements once and store them in compressed sparse row (CSR) format. In the matrix-free (MF) mode we reconstruct the source bitstrings and evaluate their contributions each time we apply $H$. On GPUs we use the MF mode.

Since we calculate the matrix elements only once in the ME mode, one might expect it to be faster. However, each multiplication in the ME mode requires reading the matrix elements and their column indices. When memory bandwidth limits the rate of sparse matrix--vector multiplication, particularly on GPUs~\cite{bell2009}, recomputing the contributions can take less time than reading them from memory.

\subsection{Exact degeneracies and convergence}
\label{sec:degeneracies}

If two degenerate states have different total momenta, we can obtain them in separate Lanczos calculations. What if they belong to the same momentum sector? Let $P_E$ project onto the eigenspace of energy $E$ in this sector. For any starting vector $v$ and nonnegative integer $j$,
\begin{equation}
   P_E H^j v=E^j P_E v .
   \label{eq:degeneracy}
\end{equation}
In exact arithmetic, all powers of $H$ acting on $v$ thus give at most one independent direction in this eigenspace, regardless of the size of the Krylov basis. In finite precision, roundoff can introduce a component along a second direction in the same eigenspace. Whether this component grows sufficiently for a second state to converge can vary from one level to another, as we will see in Sec.~\ref{sec:331}.

To resolve such degeneracies, the CPU solver provides block Lanczos~\cite{golub1977}. We start with $b$ independent vectors and apply $H$ to a block of vectors at each step. For a $g$-fold degeneracy, the projections of the starting vectors onto the eigenspace must span all $g$ directions to recover the full multiplet in exact arithmetic. This requires $b\geq g$. With thick restart, we keep $p$ Ritz vectors and leave room for at least one new block~\cite{shimizu2019}.

For both single-vector and block Lanczos, we use the residual estimated from the Lanczos recurrence to decide when to check convergence. We then apply $H$ to each requested Ritz vector and require the true residual to satisfy
\begin{equation}
  \frac{\|Hu_a-E_a u_a\|_2}{\|u_a\|_2}
  \leq \epsilon_{\mathrm{abs}}+\epsilon_{\mathrm{rel}}|E_a| .
  \label{eq:true-residual}
\end{equation}
Equation~\eqref{eq:true-residual} tests each eigenpair separately. Even when all the computed eigenpairs pass this test, we may still have missed a member of a degenerate multiplet.

\subsection{Parallelization}
\label{sec:parallel}

Since each row in Eq.~\eqref{eq:hx} can be evaluated independently, we can parallelize the Hamiltonian--vector multiplication within a single momentum sector. We use Numba~\cite{numba} for the CPU kernels and CuPy~\cite{cupy} for the GPU kernels.

On CPUs, we distribute consecutive rows among MPI processes and use mpi4py~\cite{mpi4py} for communication. Processes on the same node share a copy of the input vector or block of vectors. For a calculation involving several nodes, the nodes exchange their portions of the input. The inner products needed for reorthogonalization require a global reduction.

On a GPU, we evaluate the contributions of different scattering processes in parallel and sum them for each target state to obtain $(Hx)_t$ without storing the many-body Hamiltonian.

\subsection{Post-processing of low-energy eigenstates}
\label{sec:postprocessing}

The low-energy spectrum alone may leave the nature of the ground state uncertain. On a torus, both an FCI and a charge density wave can give several nearly degenerate ground states~\cite{fuliang_ah_fci_ttmd_prb23,liu-nonabelian-fci-prl25}. On some meshes the two sets of states even have the same total momenta. For a candidate FCI, we can use the generalized Pauli principle~\cite{bernevig-jackPauli-prl-2008} to count the allowed orbital configurations in each momentum sector~\cite{regnault-fci-prx11}. Agreement with this counting alone is then insufficient to distinguish the two phases.

In the post-processing module of EDHamPy, we select $g$ orthonormal eigenstates from the momentum sectors of interest. Let $P$ be the projector onto their span. Giving these states equal weight~\cite{regnault-fci-prx11}, we obtain the density matrix $\varrho$ and the expectation value of an observable $O$ from
\[
 P=\sum_{a=1}^{g}|\Psi_a\rangle\langle\Psi_a|,\qquad
 \varrho=P/g,\qquad
 \langle O\rangle=\operatorname{Tr}(\varrho O).
\]
This average is independent of the choice of basis within the subspace. For $g=1$ it reduces to the expectation value in a single eigenstate. For illustration, we apply the following diagnostics to the $\nu=2/3$ state in chiral TBG~\cite{tarnopolsky2019,perea2025} in Sec.~\ref{sec:tbg}.

\paragraph{Static structure factor}
Using the form factors of Eq.~\eqref{eq:ff}, we obtain the projected density and its static structure factor~\cite{perea2025},
\[
 \bar\rho_{\bq}=\sum_{il}F_{il}(\bq)c_i^\dagger c_l,\qquad
 S(\bq)=\frac{\langle\bar\rho_{\bq}\bar\rho_{-\bq}\rangle}{N_e}
        -N_e\delta_{\bq,\mathbf 0}.
\]
Long-range charge order gives a peak at the ordering wave vector. At fixed filling, the peak height grows as $N_e$ because the density correlation in the numerator scales as $N_e^2$.

\paragraph{Single-particle orbital occupation}
For one orbital per momentum, we obtain $n(\bk)=\langle c^\dagger_{\bk}c_{\bk}\rangle$ by summing the probabilities of all Fock bitstrings in which $\bk$ is occupied. Deviations from the mean $N_e/N_s$ show which regions of the band are preferentially occupied~\cite{abouelkomsan2023}. For a multicomponent system, we calculate the occupation of each component $\alpha$ and the total occupation at each momentum,
\[
  n_\alpha(\bk)=\langle c^\dagger_{\bk\alpha}c_{\bk\alpha}\rangle,\qquad
  n(\bk)=\sum_\alpha n_\alpha(\bk).
\]

\paragraph{Particle entanglement spectrum}
Tracing out $N_e-N_A$ electrons gives the reduced density matrix of the remaining $N_A$ electrons and the entanglement levels $\xi_j$~\cite{sterdyniak2011,sterdyniak-pes-prb12},
\[
 \varrho_A=\operatorname{Tr}_{N_e-N_A}\varrho,\qquad
 \varrho_A|j\rangle=\lambda_j|j\rangle,\qquad
 \xi_j=-\ln\lambda_j\quad(\lambda_j>0).
\]
We normalize $\varrho_A$ to unit trace. In each momentum sector we compare the number of levels below an entanglement gap with the number of quasihole states predicted for a candidate FCI with $N_A$ particles on the same mesh~\cite{regnault-fci-prx11,liu2021tdbg}.

At electron filling $2/3$, it is often convenient to make the particle cut in terms of holes~\cite{perea2025}. With the filled band as the hole vacuum, there are $N_s-N_e=N_s/3$ holes. Tracing out all but $N_A^{\rm h}$ of them allows us to compare the entanglement counting with the quasihole counting of a candidate state at hole filling $1/3$.

\paragraph{Spectral flow}
The first three quantities refer to fixed boundary phases $(\phi_x,\phi_y)=(\boldsymbol{\kappa}\cdot\mathbf L_1,\boldsymbol{\kappa}\cdot\mathbf L_2)$. To calculate the spectral flow, we insert a flux $\Phi$ through one cycle of the torus. This shifts $\phi_x$ by $2\pi\Phi/\Phi_0$~\cite{oshikawa2000}. At each flux, EDHamPy recalculates the projected Hamiltonian on the shifted mesh of Sec.~\ref{sec:projection} and solves
\[
 \hat H(\phi_x+2\pi\Phi/\Phi_0,\phi_y)|\Psi_a(\Phi)\rangle
 = E_a(\Phi)|\Psi_a(\Phi)\rangle,\qquad \Phi_0=h/e .
\]
We can thus follow the evolution of the low-lying states as we insert one flux quantum and check whether they are permuted while the gap above them stays open~\cite{liu2021tdbg}.

\paragraph{Many-body Chern number}
We now vary both phases $\boldsymbol{\phi}=(\phi_x,\phi_y)$. If a gap isolates the $g$ states throughout the twist torus, we obtain the integer Chern number of the subspace from its projector~\cite{hatsugai2004},
\[
 C_{\rm MB}=\frac{1}{2\pi}\int_0^{2\pi}\!d\phi_x\int_0^{2\pi}\!d\phi_y\,\mathcal F(\boldsymbol{\phi}),
 \quad
 \mathcal F=-i\operatorname{Tr}\!\left(P[\partial_{\phi_x}P,\partial_{\phi_y}P]\right).
\]
On a discrete mesh of boundary phases, we form the $g\times g$ overlap matrix $M_{ab}(\boldsymbol{\phi},\boldsymbol{\phi}')=\langle\Psi_a(\boldsymbol{\phi})|\Psi_b(\boldsymbol{\phi}')\rangle$ between neighboring points. These overlaps include the change in the single-particle orbitals with the boundary phases. For each elementary square we multiply the determinants of the four overlap matrices in counterclockwise order~\cite{fukui2005}. The phase of this product is independent of the choice of basis at each corner. Dividing this phase by the area of the square gives a local estimate of $\mathcal F$. Summing the phases over all squares and dividing by $2\pi$ gives $C_{\rm MB}$. For a ground-state manifold, the Hall conductance averaged over twists and over the $g$ states is $\overline{\sigma}_{xy}=(e^2/h)C_{\rm MB}/g$~\cite{niu1985}.

\section{Using EDHamPy}\label{sec:usage}

\subsection{Installation and a first calculation}

The source code and example inputs for EDHamPy v1.0.0 are available at \url{https://edhampy.com}. To try a small calculation, unpack the distribution and run the following commands from its top-level directory. We use Python~3.12 and Bash throughout.
\begin{verbatim}
python -m pip install -r requirements.txt
python -m edhampy solve --model edhampy/example/model_30_10.npz \
    --particles 2 --sectors 1 --num 3 --output demo
\end{verbatim}
The first command installs the dependencies for a CPU calculation. The second uses the interaction for 30 guiding-center orbitals supplied with the program. The file name refers to the ten-electron example, but we can use the same interaction for two electrons. Sector 1 then contains only 15 basis states. The three lowest energies in \texttt{demo/spectrum.csv} should be approximately $-0.11109825$, $-0.10439260$, and $-0.09772806$ in the units of the model. The file \texttt{demo/sector\_000001.npz} contains the corresponding eigenvectors and the Fock bitstrings specifying their basis.

\subsection{Starting from a continuum model: Model Forge}

A band dispersion along a high-symmetry path is useful for identifying the band of interest. To project the interaction, however, we need the Bloch wavefunctions at all momenta allowed by the finite supercell. We can perform both calculations in Model Forge. To open the graphical interface, run
\begin{verbatim}
python examples/model_forge/start_model_forge.py
\end{verbatim}
One can start from a template or specify the kinetic terms and the Fourier components of the couplings. In \emph{Bands \& checks}, select the band of interest and export \texttt{make\_hamiltonian.py}. Model Forge then diagonalizes the single-particle Hamiltonian on the grid specified in \emph{Finite momentum mesh}. It is important to check whether the selected band touches a neighboring band on this grid.

In \emph{Interaction \& particle count}, specify the relative permittivity, the screening parameter $\kappa$, and whether to retain the band dispersion. After computing the one- and two-body terms, export the input file in \emph{Review \& generate}. Its path is the argument of \verb|--model| in the \verb|solve| command.

When the particle--hole transformation is selected in Model Forge, \verb|--particles| counts holes. The interaction-induced one-body term survives even if the original dispersion is switched off. The chiral TBG examples in Secs.~\ref{sec:tbg} and~\ref{sec:36} use the electron representation at filling $2/3$. Set \verb|--particles| to 18 and 24, respectively.

\subsection{Starting from the projected interaction: user-supplied input}

If the projected matrix elements $V_{ijkl}$ are available, one can import them directly. For a single band on a $6\times 6$ mesh with one orbital per momentum, we use
\begin{verbatim}
python -m edhampy.make_model --form-factors Vijkl.npy \
    --one-body Ek.npy --K0 6 --K1 6 --output model.npz
\end{verbatim}
Here \texttt{Vijkl.npy} contains the full four-index tensor. Each index runs over the 36 orbitals in the same order as the energies $\epsilon_i$ in \texttt{Ek.npy}. Omitting \verb|--one-body| sets all $\epsilon_i$ to zero.

The option \verb|--two-body matrix_element.npz| reads a sparse table. The vector \texttt{Vc} contains the $R$ nonzero matrix elements. Each row of the $R\times 8$ integer array \texttt{klist} lists the four pairs of momentum labels in the order $i,j,k,l$. In both formats, $V_{ijkl}/2$ multiplies $c_i^\dagger c_j^\dagger c_k c_l$ by default.

For multiband or multicomponent calculations on CPUs, we label the orbitals at each momentum by a component index $\alpha$. In \verb|make_model|, \verb|--components| sets the number of components $N_{\rm comp}$ at each momentum. On a $K_0\times K_1$ mesh the orbital index is $(k_x K_1+k_y)N_{\rm comp}+\alpha$, where $k_x$, $k_y$ and $\alpha$ start at zero. For $N_{\rm comp}>1$, the sparse file also contains an $R\times 4$ integer array \texttt{components} with the component labels in the same order as the momenta.

If the particle numbers $N_\alpha$ are separately conserved, one can fix them in \verb|solve|. For the Halperin $(331)$ model in Sec.~\ref{sec:331}, \verb|--components 2| gives two orbitals per guiding center, and \verb|--particles 12 --component-counts 6,6| selects $N_\uparrow=N_\downarrow=6$.

\subsection{Choosing the solver parameters}

By default, \verb|solve| diagonalizes the Hamiltonian separately in each momentum sector. The option \verb|--sectors 0,9,18| restricts the calculation to the three indicated sectors. The option \verb|--num| sets the number $k$ of states requested in \emph{each} sector. To measure the gap above a multiplet, we need at least one state above it.

The option \verb|--maxiter| limits the number of Hamiltonian--vector products used to expand the Krylov basis in each sector. The default is 200. Each vector in a block counts separately, and the count continues across restarts. Additional products used to check the true residuals do not count toward this limit. The option \verb|--fail-on-unconverged| gives a nonzero exit status if a requested eigenpair fails the convergence test.

On CPUs, \verb|--ME-storage matrix_elements| (the default) stores the matrix, whereas \verb|--ME-storage matrix_free| selects MF mode. To construct the Lin tables, we can divide each Fock bitstring into two (the default), three or four parts with \verb|--split|. To specify their widths, list them from low to high bits with \verb|--lin-block-widths|.

If we expect a $g$-fold degeneracy within one sector, we use block Lanczos on the CPU. We set \verb|--lanczos-block-size| to at least $g$ and check whether the multiplicities change upon increasing the block width.

Even in MF mode we need to store the Krylov basis. On CPUs, Lanczos iteration runs without restart by default. Use \verb|--restart thick| to enable thick restart. To limit the Krylov basis to $m$ vectors and retain $p$ Ritz vectors at each restart, use \verb|--krylov-dim| and \verb|--restart-keep|. For ten states on a CPU with $m=60$ and $p=30$, add
\begin{verbatim}
--num 10 --restart thick --krylov-dim 60 --restart-keep 30
\end{verbatim}
When memory and the sector dimension permit, we suggest starting with $m\geq 2p\geq 6k$. For block Lanczos, the $m-p$ remaining places must accommodate at least one new block.

On CPUs, we can distribute the calculation within a single momentum sector over multiple MPI processes on one or more nodes. For example, to use four processes, prefix the command with \verb|mpiexec -n 4| and append \verb|--mpi|. The option \verb|--parallel| enables multithreading within each CPU process, if available.

For a single-component system with one orbital per momentum, we can perform the calculation on an NVIDIA GPU with a CUDA~12-compatible driver. Install the dependencies with \verb|python -m pip install -r requirements-gpu.txt| and add \verb|--backend gpu| to \verb|solve|. The GPU solver uses two-part Lin tables and single-vector thick-restart Lanczos with matrix-free Hamiltonian--vector multiplication.

To change the filling at fixed interaction and mesh, change \verb|--particles| and choose a new output directory.

\subsection{Selecting and analyzing low-energy states}
\label{sec:analyze}

The lowest $g$ states of the system need not be the lowest $g$ states of any one sector. We first compare the energies in \texttt{spectrum.csv} across sectors. For instance, in the 27-cell example of Sec.~\ref{sec:tbg}, the three lowest states occur in three different sectors. In the 36-cell example of Sec.~\ref{sec:36}, all three occur in sector 0.

The command \verb|analyze| reads the output directory of \verb|solve|. In \verb|--states| each pair gives a sector and the number of states to keep, starting from the lowest energy in that sector. For the 27-cell calculation saved in \texttt{tbg27}, we use
\begingroup\small
\begin{verbatim}
python -m edhampy analyze --input tbg27 --states 0:1,9:1,18:1 \
    --structure-factor --occupation --hole-cut 3
\end{verbatim}
\endgroup
For the 36-cell sample the selection would be \verb|--states 0:3|. EDHamPy reads the eigenvectors one sector at a time and gives each selected state weight $1/g$. For the entanglement spectrum it adds the weighted contributions to the reduced density matrix \emph{before} diagonalizing it. Here \verb|--hole-cut 3| retains three holes. To retain three electrons instead, use \verb|--particle-cut 3|. The option \verb|--csv-only| in \verb|solve| saves only the energies, residuals and convergence flags, so one must omit it to analyze the eigenvectors.

For multicomponent models, \verb|--occupation| gives the occupations of the individual components and their sum. The argument of \verb|--particle-cut| is the total number of particles retained across all components.

The option \verb|--hole-cut| requires electron eigenstates with one orbital per momentum. If we have already performed the particle--hole transformation in Model Forge, we use \verb|--particle-cut| to specify how many holes to retain.

To obtain the spectral flow and the many-body Chern number in Fig.~\ref{fig:tbg-post}, we use the same initial selection and vary the boundary phases,
\begingroup\small
\begin{verbatim}
python -m edhampy analyze --input tbg27 --states 0:1,9:1,18:1 \
    --flux-quanta 3 --steps-per-flux 20 --chern-grid 60 60
\end{verbatim}
\endgroup
The first scan inserts three flux quanta in steps of $\Phi_0/20$. The second divides each cycle of the twist torus into 60 intervals. At each twist the program repeats the band projection and diagonalizes the Hamiltonian sector by sector. It checks the selected states against the lowest levels in all sectors to determine whether a gap still separates the manifold from the other states.

In this version, the calculations of $S(\bq)$, the spectral flow and the many-body Chern number require an electron model with one orbital per momentum. Both scans start from a momentum-resolved calculation at zero twist. The form factors needed for $S(\bq)$ and the overlaps at different twists require the underlying Bloch wavefunctions. Model Forge saves the projection settings with the model so that these wavefunctions can be recalculated. If one supplies only $V_{ijkl}$ and $\epsilon_i$ at a single twist, these data alone do not determine the projected density or the Hamiltonian at other twists.

\section{Validation, applications, and performance benchmarks}
\label{sec:examples}

For a given interaction we can test the many-body solver by comparing its eigenvalues with those of an independent ED program. Starting instead from a continuum model, we can also test the band projection. We carry out both comparisons below. We then examine the memory and time required for a larger sample and ask how reliably the solver resolves an exact degeneracy.

\subsection{Electrons in the lowest Landau level on a torus}
\label{sec:ll}

We first consider $N_e=10$ spin-polarized electrons in the lowest Landau level on a rectangular torus with $L_x/L_y=1.01$. With $N_\phi=30$ flux quanta threading the torus, the filling factor is $\nu=1/3$. In the Landau gauge, we label the guiding-center orbitals by $j=0,\ldots,N_\phi-1$. If $n_j$ denotes the occupation of orbital $j$, the total momentum along $y$, in units of $2\pi/L_y$, is
\begin{equation}
 K_y=\sum_{j=0}^{N_\phi-1}j n_j \pmod{N_\phi}.
 \label{eq:ky}
\end{equation}
We work in the $K_y=0$ sector, which contains $1\,001\,402$ Fock bitstrings before any further reduction by magnetic translations~\cite{haldane1985}.

We set $\epsilon_j=0$ since the kinetic energy is constant within a Landau level. We omit the $\bq=0$ term of the Coulomb interaction to account for a uniform neutralizing background. For the same $V_{ijkl}$, we compare the ten lowest energies obtained with EDHamPy and DiagHam~\cite{diagham}. In EDHamPy we use thick-restart Lanczos with a block of two vectors on the CPU (ME mode) and a single starting vector on the GPU (MF mode).

Only six energies are distinct to the precision shown in Table~\ref{tab:ll}. Both calculations reproduce the multiplicities obtained with DiagHam. Counting each state separately, we find that the total energies agree with the DiagHam values to within $6\times10^{-14}E_C$, where $E_C=e^2/(4\pi\epsilon_0\epsilon_r\ell_B)$ and $\ell_B$ is the magnetic length.

\begin{table}[htbp]
\centering
\caption{Ten lowest energies in the $K_y=0$ sector for $N_e=10$ and $N_\phi=30$. The index $a$ counts states in order of increasing energy. $E_1$ is the lowest energy in this sector.}
\label{tab:ll}
\smallskip
\small
\begin{tabular*}{\linewidth}{@{\extracolsep{\fill}}ccc@{\hspace{2.8em}}ccc@{}}
\toprule
$a$ & $E_a/E_C$ & $(E_a-E_1)/E_C$ & $a$ & $E_a/E_C$ & $(E_a-E_1)/E_C$\\
\midrule
$1,2$ & $-2.60975723293$ & $0.00000000000$ & $6,7$  & $-2.60524015691$ & $0.00451707602$\\
$3,4$ & $-2.60923253040$ & $0.00052470253$ & $8$    & $-2.60357000428$ & $0.00618722865$\\
$5$   & $-2.60742331874$ & $0.00233391419$ & $9,10$ & $-2.60085425189$ & $0.00890298104$\\
\bottomrule
\end{tabular*}
\end{table}

\subsection{Two-thirds filling of a chiral twisted bilayer graphene band}
\label{sec:tbg}

We next consider the 27-cell sample of Perea-Causin \emph{et al.}~\cite{perea2025}. We restrict 18 electrons to one spin, one valley and the flat $C=1$ conduction band of chiral TBG at the magic angle. We work in the electron representation. The source file for Fig.~1(a) of Ref.~\cite{perea2025} gives the lowest 15 energies in each of the 27 momentum sectors.

The supercell in Ref.~\cite{perea2025} gives the mesh in Fig.~\ref{fig:meshes}(b). With $\mathbf b_1$ and $\mathbf b_2$ at $60^\circ$, we have
\begin{equation}
 S=\begin{pmatrix}6&3\\1&5\end{pmatrix},\qquad
 \mathbf u=\frac{5\mathbf b_1-\mathbf b_2}{27},\qquad
 \bk_m\equiv m\mathbf u,\quad m=0,\ldots,26.
 \label{eq:tbgmesh}
\end{equation}
The first column of $S^{-1}$ gives $\mathbf u$ and the second gives $-6\mathbf u$ modulo a reciprocal lattice vector. Thus one integer $t=\sum_{\rm occ}m\bmod 27$ labels the total momentum. We identify the published sectors $s=1,\ldots,27$ with $t=(6-s)\bmod 27$ by comparing the sector spectra.

As in Ref.~\cite{perea2025}, we set the tunneling between like sublattices to zero and project the unscreened Coulomb interaction onto the flat band. We take $\epsilon_r=5$ and $\kappa=0$ in Eq.~\eqref{eq:screen} and omit $\bq=0$. Reference~\cite{perea2025} specifies the model and supercell but does not give all the numerical parameters needed to reproduce Fig.~1(a). We therefore describe separately how we reconstruct the Bloch wavefunctions and how we set the energy scale.

We take a graphene lattice constant $a=2.46$~\AA{} and a twist angle $\theta\simeq1.08207^\circ$, with $k_\theta=8\pi\sin(\theta/2)/(3a)$. To set the length scale we use $\hbar v_F=\sqrt{3}a|t_0|/2$ with $|t_0|=2.74$~eV~\cite{kundu2011} and take $0.586\,\hbar v_F k_\theta=110$~meV~\cite{tarnopolsky2019}. The rounded coupling $0.586$ enters only this estimate. In units of $\hbar v_F k_\theta$, the tunneling between opposite sublattices is $0.58566351$ and the sublattice potentials are $\pm0.1$ in order separate the two central bands. For the Bloch wavefunctions we use a $7\times7$ plane-wave basis with both reciprocal indices running from $-3$ to 3.  We select the upper band and set its dispersion to zero. We compare the two spectra without rescaling the calculated energies.

\begin{figure}[!htb]
\centering
\includegraphics[width=.96\linewidth]{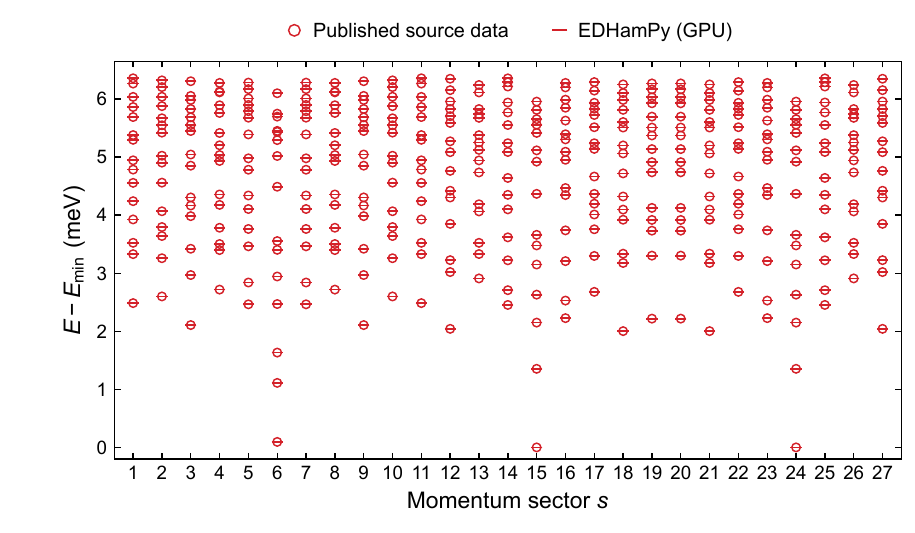}
\caption{Low-energy spectrum of 18 electrons in the $C=1$ band of chiral TBG. Circles show the numerical data for Fig.~1(a) of Ref.~\cite{perea2025} and horizontal bars show the EDHamPy GPU results. We subtract the minimum over all 27 sectors separately for each spectrum.}
\label{fig:tbg27}
\end{figure}

In order of increasing energy, the three lowest states occur in sectors $s=24$, 15, and 6 in both spectra (Fig.~\ref{fig:tbg27}). We find a splitting of $0.094436$~meV and a gap of $1.016538$~meV between the third and fourth states. The corresponding values in Ref.~\cite{perea2025} are $0.094429$ and $1.016508$~meV. Matching the energies in ascending order within each sector gives a maximum absolute difference of $4.96\times10^{-5}$~meV over all 405 excitation energies.

To check the solver separately, we use the same projected Hamiltonian on an NVIDIA RTX 2000 Ada Generation Laptop GPU in MF mode and on the CPU in ME mode. Both use thick-restart Lanczos with a maximum of 90 vectors and retain 36 at restart. The largest true residual on the GPU is $7.44\times10^{-11}$~meV. In the three sectors containing the lowest states, the CPU and GPU total energies agree to within $2.45\times10^{-12}$~meV for all 45 levels before subtraction of the minimum.

\par\medskip\noindent\begin{minipage}{\linewidth}
The chiral TBG preset in Model Forge and the following commands use the same projection. To generate the 27-cell input and solve all 27 sectors on a GPU, we run
\begingroup\small
\begin{verbatim}
python -m edhampy.tbg --sites 27
python -m edhampy solve --model examples/benchmark/tbg/tbg_27_18.npz \
    --particles 18 --backend gpu --num 15 --krylov-dim 90 \
    --restart-keep 36 --maxiter 1600 --fail-on-unconverged --output tbg27
\end{verbatim}
\endgroup
\end{minipage}

\paragraph{Characterizing the three lowest states}
On this mesh, a $\nu=2/3$ FCI and a charge density wave that triples the unit cell can give three low-lying states in precisely the same momentum sectors~\cite{perea2025}. To distinguish them, we use the eigenvectors saved in \texttt{tbg27} and the commands in Sec.~\ref{sec:analyze}. We select the lowest state in each of the sectors $t=9$, 18, and 0 and give the three states equal weights.

\begin{figure}[!htbp]
\centering
\includegraphics[width=\linewidth]{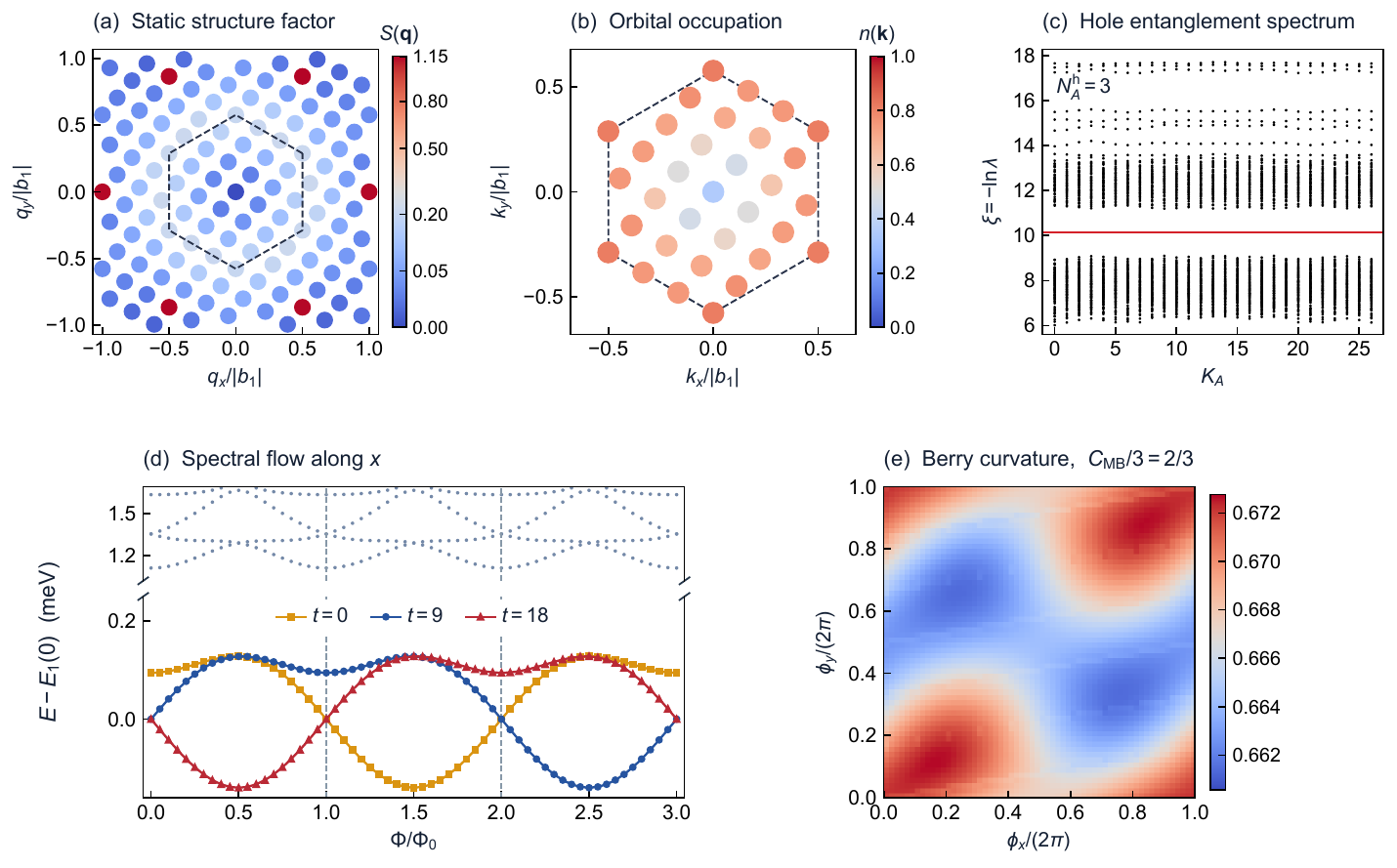}
\caption{Low-energy states of the 27-cell system in Fig.~\ref{fig:tbg27}. (a) Static structure factor and (b) electron occupation at zero twist. The dashed hexagons outline the first moir\'e Brillouin zone. Equivalent boundary points are repeated in (b). (c) Entanglement spectrum for a cut retaining three of the nine holes. The red line lies in the entanglement gap. (d) Spectral flow at $\phi_y=0$, relative to the lowest energy at zero flux. Only excited levels between $1.02$ and $1.69$~meV are shown. (e) Berry curvature of the triplet, plotted as $2\pi\mathcal F/3$ so that its average over the twist torus is $C_{\rm MB}/3$.}
\label{fig:tbg-post}
\end{figure}

The largest peaks in $S(\bq)$ occur at the six shortest nonzero moir\'e reciprocal lattice vectors [Fig.~\ref{fig:tbg-post}(a)]. They reflect the periodicity of the moir\'e potential~\cite{perea2025}. A tripling of the unit cell would give additional peaks inside the first Brillouin zone or on its boundary. We see no such pronounced peaks. The orbital occupation, on the other hand, varies appreciably across the zone [Fig.~\ref{fig:tbg-post}(b)]. It is smallest at $\Gamma$ and ranges from $0.354$ to $0.813$ about the mean of $2/3$.

Since 18 electrons leave nine holes in the band, we can test the quasihole counting of the $1/3$ Laughlin state by tracing out six of the holes~\cite{sterdyniak2011,perea2025}. In Fig.~\ref{fig:tbg-post}(c), $K_A$ is the sum modulo 27 of the orbital indices $m$ of the three retained holes. The corresponding change in electron momentum is $-K_A$ modulo 27. The largest gap in the entanglement spectrum is $\Delta\xi=2.105$. Of the $1\,710$ levels below it, there are 64 in each sector with $K_A$ divisible by 3 and 63 in each of the other sectors. We obtain precisely these numbers by enumerating configurations of three holes on a ring of 27 orbitals with at most one hole in any three consecutive orbitals~\cite{regnault-fci-prx11}.

Inserting one flux quantum increases $\phi_x$ by $2\pi$ and advances each momentum by $\mathbf u$ in Eq.~\eqref{eq:tbgmesh}. On identifying the shifted mesh with the original one, the total momentum label therefore changes by 18 modulo 27. We follow the lowest energy $\mathcal E_t$ in each of the three sectors in steps of $\Phi_0/20$ [Fig.~\ref{fig:tbg-post}(d)]. We find $\mathcal E_t(\Phi+\Phi_0)=\mathcal E_{(t+18)\bmod 27}(\Phi)$ to within $4\times10^{-13}$~meV. Thus the three branches cycle as $0\to18\to9\to0$ and return to their initial values after three flux quanta.

We next vary both boundary phases from 0 to $2\pi$ in steps of $2\pi/60$. The same three sectors contain the lowest states at all $61\times61$ sampled points, including the endpoints. The minimum of $E_4-E_3$ is $1.016538$~meV, whereas the largest splitting $E_3-E_1$ is $0.280759$~meV. Summing the Berry phases over the $60\times60$ elementary squares gives $C_{\rm MB}=2$ for the triplet [Fig.~\ref{fig:tbg-post}(e)]. The resulting $\overline{\sigma}_{xy}=2e^2/(3h)$, together with the entanglement counting and the structure factor, supports the identification of the $\nu=2/3$ FCI on this torus~\cite{perea2025}.

\subsection{Spectrum and computational cost on a 36-cell torus}
\label{sec:36}

At the same filling and with the same band and interaction as in Sec.~\ref{sec:tbg}, we place 24 electrons on the $6\times6$ mesh in Fig.~\ref{fig:meshes}(c). We label the momentum sectors by $6K_x+K_y$, where $K_x$ and $K_y$ are the sums of the occupied momentum indices in the two directions, each taken modulo 6. The dimension at $\bK=0$ grows from $173\,593$ to $34\,770\,492$.

\begin{figure}[!htb]
\centering
\includegraphics[width=.94\linewidth]{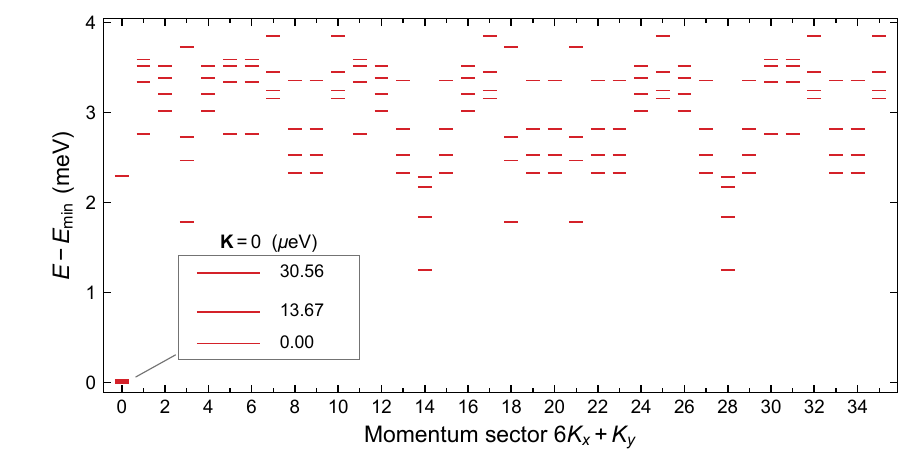}
\caption{The four lowest energies in each momentum sector for 24 electrons in the $C=1$ band of chiral TBG. We subtract the minimum over all 36 sectors in the first single-node ME calculation. The inset resolves the three lowest levels at $\bK=0$ in $\mu$eV.}
\label{fig:tbg36}
\end{figure}

The three lowest states occupy distinct sectors in Fig.~\ref{fig:tbg27} but all have $\bK=0$ in Fig.~\ref{fig:tbg36}. Their splitting decreases from $0.094436$ to $0.030565$~meV. The gap to the fourth state, now in sector 14, increases from $1.016538$ to $1.215945$~meV. Since the tori also differ in shape, this comparison cannot isolate the effect of size.

How much memory do we save by applying the Hamiltonian directly? For each allowed scattering process involving four distinct orbitals, we count the ways of placing the other 22 electrons in the remaining 32 orbitals at the required momentum. Summing over directed processes gives $18\,678\,263\,040$ off-diagonal entries at $\bK=0$. Their complex double-precision values alone occupy $278$~GiB, before storing any column indices. A single vector occupies $0.518$~GiB. Thus a matrix-free (MF) calculation can dispense with the $278$~GiB but still needs, for example, $12.4$~GiB for 24 Krylov vectors.

We calculate the four lowest energies in each sector in turn. We use one or four nodes of the DigiMat cluster at ShanghaiTech University, each with Intel Xeon 6966P-C processors and about $753$~GiB of memory. We run one single-threaded MPI process per physical core, giving 192 processes on one node and 768 on four nodes.

In both ME and MF modes, we keep 12 of 24 vectors at restart and set the absolute residual tolerance to $10^{-10}$~meV with zero relative tolerance. For each of the four CPU configurations we first run a separate warm-up calculation at $\bK=0$ and then make three passes over all sectors. Over the 12 passes the largest true residual is $9.99\times10^{-11}$~meV. The energies agree with those of the first single-node ME pass to within $8.19\times10^{-12}$~meV.

\begin{table}[!htb]
\centering
\caption{Wall times for 24 electrons in 36 cells. At $\bK=0$, setup and solve times are in seconds and the total time is in minutes. The last column gives the time in hours for a complete pass over all 36 sectors. We report the mean of three passes for each CPU configuration and a single pass for the GPU.}
\label{tab:tbg36}
\smallskip
\small
\begin{tabular*}{\linewidth}{@{\extracolsep{\fill}}llrrrr@{}}
\toprule
 & & \multicolumn{3}{c}{$\bK=0$} & \\
\cmidrule(lr){3-5}
Hardware & Mode & Setup (s) & Solve (s) & Total (min) & All 36 sectors (h)\\
\midrule
CPU, one node & ME & 27.9 & 308.4 & 5.61 & 4.42\\
CPU, one node & MF & 1.6 & 614.4 & 10.27 & 8.19\\
CPU, four nodes & ME & 9.4 & 200.0 & 3.49 & 2.79\\
CPU, four nodes & MF & 3.8 & 328.1 & 5.54 & 4.39\\
\midrule
RTX 4090D & MF & 33.4 & 123.8 & 2.62 & 1.83\\
\bottomrule
\end{tabular*}

\end{table}

On the CPU, setup includes reading the input, constructing the basis and, in ME mode, assembling the matrix. The solve time includes the residual checks. The total at $\bK=0$ also includes output and cleanup. We time each pass from the start of the first sector to the end of the last, excluding the warm-up. At $\bK=0$, on one node, storing the matrix increases the setup time from $1.6$ to $27.9$~s but reduces the solve time from $614.4$ to $308.4$~s (Table~\ref{tab:tbg36}). The total time thus decreases from $10.27$ to $5.61$~min. For a complete pass, increasing the number of nodes from one to four gives a speedup of $1.58$ in ME mode and $1.87$ in MF mode. The linear scalability of parallel computing will be optimized in the future release.

On a single NVIDIA GeForce RTX~4090D the MF calculation takes $2.62$~min at $\bK=0$. For all 36 sectors, we measure $1.83$~h on the GPU, compared with an average of $2.79$~h on four CPU nodes in ME mode.

\subsection{Exact degeneracies in the two-component Halperin (331) model}
\label{sec:331}

The three lowest states in Figs.~\ref{fig:tbg27} and~\ref{fig:tbg36} have a small but finite splitting. For a parent Hamiltonian, several ground states can have exactly the same energy even on a finite torus. We consider two components of electrons in the lowest Landau level on a square torus. We use the torus pseudopotentials corresponding to relative angular momentum one for electrons of the same component and zero for electrons of different components. The only nonzero coefficients are~\cite{jeong2015}
\begin{equation}
 V_1^{\uparrow\uparrow}=V_1^{\downarrow\downarrow}
 =V_0^{\uparrow\downarrow}=1.
 \label{eq:331}
\end{equation}
The Halperin $(331)$ wave function vanishes as the third power of the separation between two electrons of the same component and as the first power for different components~\cite{halperin1983}. It therefore avoids precisely the pair channels in Eq.~\eqref{eq:331}. For the corresponding Abelian state the expected ground-state degeneracy on a torus is $|\det\mathsf{K}|=8$, with $\mathsf{K}=\bigl(\begin{smallmatrix}3&1\\1&3\end{smallmatrix}\bigr)$~\cite{wen1993}.

We take $N_\phi=24$ and $N_\uparrow=N_\downarrow=6$, corresponding to a total filling of $1/2$. There are 48 single-particle orbitals and $\binom{24}{6}^2=18\,116\,083\,216$ Fock bitstrings at fixed component populations. Resolving $K_y$ as in Eq.~\eqref{eq:ky}, with $n_j=n_{j\uparrow}+n_{j\downarrow}$, leaves $754\,838\,884$ Fock bitstrings in the $K_y=0$ sector. We do not further resolve the magnetic translation quantum numbers.

We request five states in each of the 24 sectors using block Lanczos with starting block width $b=2$. We run the CPU solver in MF mode on four DigiMat nodes with the same 768 MPI processes as in Sec.~\ref{sec:36}. With full reorthogonalization and thick restart, we retain 18 Ritz vectors out of a maximum subspace dimension of 36. We set the random seed to 512 and take $\epsilon_{\rm abs}=10^{-10}$ and $\epsilon_{\rm rel}=0$ in Eq.~\eqref{eq:true-residual}.

\begin{figure}[!htb]
\centering
\includegraphics[width=.94\linewidth]{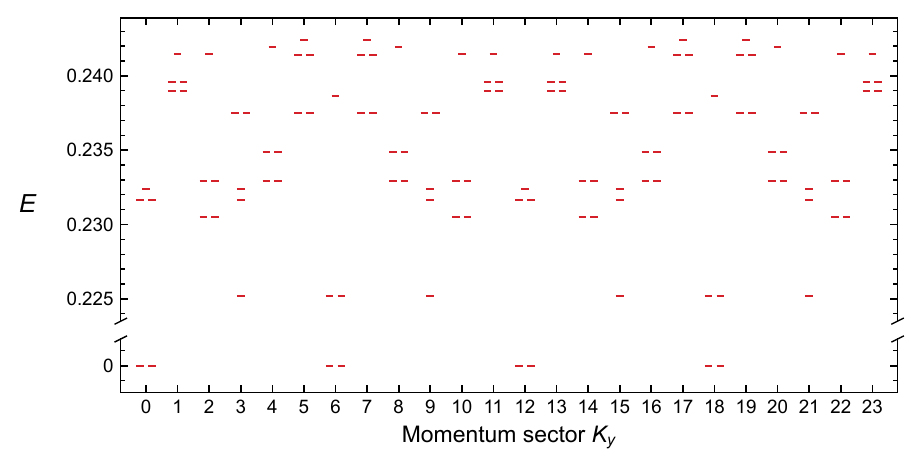}
\caption{Low-energy spectrum of the Halperin $(331)$ parent Hamiltonian for $N_\phi=24$ and $N_\uparrow=N_\downarrow=6$. Each bar represents one of the five states obtained with $b=2$ in a given $K_y$ sector. We separate degenerate states horizontally and show the unshifted energies in the units of Eq.~\eqref{eq:331}. The vertical axis is broken between the zero modes and the excited states.}
\label{fig:331}
\end{figure}

We find two zero modes in each of the sectors $K_y=0$, 6, 12, and 18 [Fig.~\ref{fig:331}]. The eight states have $|E|<6\times10^{-15}$ and account for the expected torus degeneracy. The lowest positive energy over all sectors is $0.22521520$, attained for example at $K_y=3$. The largest true residual among the 120 eigenpairs is $9.92\times10^{-11}$. Translating all electrons by one guiding-center orbital changes $K_y$ by 12 modulo 24 and leaves the interaction invariant. The five energies in sectors related by this translation agree to within $10^{-14}$.

We fix $K_y=0$ and repeat the calculation for $b=1$, 2, and 3 with the same restart parameters and residual tolerance. The $b=2$ row of Table~\ref{tab:331} uses the same five energies as Fig.~\ref{fig:331} at $K_y=0$.

\begin{table}[!htb]
\centering
\caption{Energies returned for the Halperin $(331)$ model at $K_y=0$ in the units of Eq.~\eqref{eq:331}, ordered separately for each block width $b$. The energies and the largest true residual $r_{\max}$ refer to the first run. Wall times are averages over three runs after a separate warm-up.}
\label{tab:331}
\smallskip
\small
\setlength{\tabcolsep}{3pt}
\begin{tabular*}{\linewidth}{@{\extracolsep{\fill}}crrrrrrr@{}}
\toprule
$b$ & $10^{15}E_1$ & $10^{15}E_2$ & $E_3$ & $E_4$ & $E_5$ & $10^{11}r_{\max}$ & Time (s)\\
\midrule
1 & $-3.445$ & $-0.418$ & 0.23167212 & 0.23241485 & 0.26430854 & 2.635 & 8\,796\\
2 & $ 1.383$ & $ 5.650$ & 0.23167212 & 0.23167212 & 0.23241485 & 7.602 & 12\,518\\
3 & $-1.587$ & $-1.587$ & 0.23167212 & 0.23167212 & 0.23241485 & 6.884 & 19\,530\\
\bottomrule
\end{tabular*}
\end{table}

All three calculations recover both zero modes. The difference first appears at the lowest positive energy in this sector, $E\simeq0.23167212$. For $b=1$ this energy occurs only once, followed by $0.23241485$ and $0.26430854$. For $b=2$ and 3 it occurs twice, so that $0.23241485$ becomes the fifth energy. The two block calculations agree to within $7.24\times10^{-15}$ for all five energies. In each run we verify the orthogonality of the five vectors by evaluating their Gram matrix $G_{ab}=\langle u_a|u_b\rangle$. We find $\|G-I\|_\infty<1.5\times10^{-14}$.

The single-vector calculation thus resolves two zero modes in this sector but misses one member of the first excited doublet, even though its largest true residual is the smallest of the three. Equation~\eqref{eq:true-residual} tests each returned eigenpair individually and cannot detect a missing state. In this example, increasing $b$ from 2 to 3 leaves the five energies unchanged within numerical precision and increases the wall time by 56\%.

\section{Discussion and outlook}
\label{sec:discussion}

The choice of a finite sample enters an ED calculation for a moir\'e system twice. It determines the momenta at which we calculate the Bloch wavefunctions and hence the interaction matrix elements in Eq.~\eqref{eq:V}. It also determines the possible total momenta of the many-body states. For instance, if the ordering wave vector of a charge density wave is absent from the mesh, the periodic boundary conditions may disfavor this state. In comparing different system sizes, it is thus useful to vary the shape of the supercell as well and to check which ordering wave vectors the samples have in common. Even at fixed size the two effects can occur together. In Fig.~\ref{fig:meshes}(a) the two independent momentum labels have periods 9 and 3, whereas in Fig.~\ref{fig:meshes}(b) one momentum generates all 27 points. The two meshes generally give different projected interactions. Even if we use the same mesh, we must first identify the correspondence between the momentum labels before we can compare two spectra sector by sector, as we did in Sec.~\ref{sec:tbg}.

The choice of solver depends in part on how much memory is available. In the 36-cell TBG example, storing the matrix on the CPU saves more time during the Lanczos iteration than it costs to assemble the matrix. On a single GPU, generating the matrix elements as needed allows us to carry out the same calculation with 24~GB of device memory. The Krylov vectors themselves can still require considerable memory. For the two-component system in Sec.~\ref{sec:331}, a single complex vector at $K_y=0$ occupies $11.25$~GiB, so that a basis of 36 vectors requires about $405$~GiB. We will describe the algorithms and the implementation choices that improve the performance of EDHamPy in more detail in a forthcoming paper~\cite{lu-edhampy-preparation}, where we also show how to optimize the linear scalability of parallel computing.

We will extend the GPU solver to multiband and multicomponent systems and implement block Lanczos to resolve exact degeneracies such as those in the Halperin $(331)$ model. To reduce the memory needed for Lin tables on the GPU, we will allow each Fock bitstring to be divided into more than two parts. For systems in which the Krylov vectors no longer fit in the memory of a single GPU, we will distribute the calculation within a given momentum sector across multiple GPUs.

For the two fractional quantum Hall systems on a torus (Secs.~\ref{sec:ll} and~\ref{sec:331}), we use only $K_y$ to label the momentum sectors. The \href{https://github.com/LuCiDE-cn/EDHamPy}{Legacy version of EDHamPy}, also benchmarked with DiagHam and references, uses the symmetry under magnetic translations of the center of mass~\cite{haldane1985,bernevig-translation-prb12} to divide each $K_y$ sector into smaller blocks. We will implement the same reduction in the new solver and benchmark it against the Legacy solver by comparing the many-body spectra in each magnetic momentum sector.

Other extensions of interest include Lanczos iteration with partial reorthogonalization~\cite{simon1984} and Davidson's method~\cite{davidson1975}. We also plan to extend the analysis of the many-body wavefunctions. For example, real-space density correlations would show the spatial pattern associated with a peak in $S(\bq)$. The expectation value of a pair annihilation operator vanishes in a state of fixed particle number, but one can still study how pairing correlations evolve with filling by examining the two-particle reduced density matrix. The latter will be useful study superconductivity using ED. In \tmo{}, where signatures of superconductivity have been observed near FCIs, the inferred coherence length of about four moir\'e periods is comparable to the linear dimensions of samples accessible to ED~\cite{xu-SCmote2-science26,nosov-anyon-prl26,pichler-anyon-newton26}. 

The 36-cell example illustrates that a calculation for which the matrix alone would occupy hundreds of GiB can now be carried out on a consumer GPU. With the graphical interface Model Forge, we hope EDHamPy will make easier for a wider community to study fractional topological order, in particular for researchers developing continuum models to examine the effects of interactions in the bands they obtain. An experimentalist can also uses it and ask, for instance, over what range of twist angles or displacement fields a candidate FCI remains stable. Such calculations may help identify promising conditions for realizing these states in the laboratory.

\section*{Code and data availability}

EDHamPy v1.0.0 is not yet available at \url{https://edhampy.com}. Only the legacy version is available. EDHamPy v1.0.0 will be made public when the manuscript is accepted for publication.

\section*{Acknowledgements}
Xin Lu acknowledges financial support from the Quantum Science and Technology-National Science and Technology Major Project (Grant No. 2025ZD0300500) and the National Natural Science Foundation of China (Grant No. 12404221). Jianpeng Liu acknowledges support from the National Natural Science Foundation of China (Grants No. U23A6002 and No. 12550403), the National Key Research and Development Program of China (Grants No. 2024YFA1410400 and No. 2022YFA1604400/03), the Strategic Priority Research Program of the Chinese Academy of Sciences (Grant No. XDB1710000), and the Shanghai Science and Technology Innovation Action Plan (Grant No. 24LZ1401100). Yifei Guan acknowledges support from the National Natural Science Foundation of China (Grant No. 12504193).

We acknowledge the support of the HPC Platform and the GenAI Platform of ShanghaiTech University. We used the Digital Materials High Performance Computing cluster (DigiMat HPC) at ShanghaiTech University and the computing cluster of the Liaoning Academy of Materials (LAM) to develop and test EDHamPy. Xin Lu thanks Nicolas Regnault for valuable discussions on the design and development of exact diagonalization software.

\section*{Declaration of generative AI and AI-assisted technologies in the manuscript preparation process}

We used large language model to assist with English language editing, code implementation, debugging, and performance optimization. The authors revised the resulting text and take full responsibility for the content of the published article. The authors also human-checked the released code implementations and verified their accuracy.

\begingroup
\small
\raggedright
\setlength{\bibsep}{3.2pt plus 1pt minus .5pt}
\bibliographystyle{elsarticle-num}
\bibliography{reference,references_FCI_ED_uncited_18}
\endgroup
\end{document}